\documentclass[conference]{IEEEtran}

\IEEEoverridecommandlockouts

\usepackage{cite}
\usepackage{amsmath,amssymb,amsfonts}
\usepackage{graphicx}
\usepackage{grffile}
\graphicspath{{Figures/}{./}}
\usepackage{algorithm}
\usepackage{algpseudocode}
\usepackage{float}
\usepackage{booktabs}
\usepackage{multirow}
\usepackage{array}
\usepackage{url}
\usepackage{hyperref}
\usepackage[font=footnotesize,labelfont=bf,textfont=it]{caption}

\begin{document}

\title{VAIA Finance Readiness Benchmark: A Comprehensive Evaluation Framework for Enterprise Finance and Sustainability}

\author{
\IEEEauthorblockN{Sathvik N G\IEEEauthorrefmark{1}, Shruthi Cauvery\IEEEauthorrefmark{1}, Satish Herakal\IEEEauthorrefmark{2}, Srajan Tyagi\IEEEauthorrefmark{1}, Shamanth N\IEEEauthorrefmark{1}, Prakshal Jain\IEEEauthorrefmark{1}}
\IEEEauthorblockA{\IEEEauthorrefmark{1}Vaia Investment Advisory LLP\\Email: \{sathvik, shruthi, srajan.tyagi, shamanth.n, prakshal.jain\}@vaia.co.in}
\IEEEauthorblockA{\IEEEauthorrefmark{2}RV University\\Email: satishherakalmtech25@rvu.edu.in}
}

\maketitle

\begin{abstract}
Enterprise investment workflows are rapidly adopting Large Language Models (LLMs), yet existing financial benchmarks mostly measure isolated question-answering rather than whether a model is trustworthy for production use. High benchmark performance does not necessarily mean a model can ground responses in enterprise documents, perform accurate multi-step financial computations, reason over India-specific regulations, or generate complete investment deliverables. These gaps motivate four hypotheses centered on grounding and trust, financial computation, India-specific expertise, and deliverable readiness.

This work introduces the VAIA Finance Readiness Benchmark (VAIA-FRB), a workflow-oriented framework that validates these hypotheses through realistic enterprise workflows rather than conventional question-answering. The benchmark is built using a standardized methodology comprising the VAIA Financial Corpus, synthetic benchmark generation, subject matter expert (SME) validation, and standardized evaluation. Each instance carries its own context, supporting evidence, grounded document excerpts, a curated golden reference answer, variants, and structured metadata, keeping assessment consistent across heterogeneous financial domains.

The framework covers business capabilities, including investment research, due diligence, regulatory analysis, valuation, financial reporting, and deliverable generation, and technical capabilities, including document grounding, factual consistency, numerical correctness, hallucination resistance, financial reasoning, and domain expertise. By separating construction from evaluation and applying standardized prompting with multi-stage assessment, the benchmark measures whether Finance Vertical LLMs are ready for production, not just how they score.
\end{abstract}


\section{Introduction}

LLMs are increasingly being adopted to support enterprise investment workflows, including investment research, due diligence, valuation, regulatory analysis, financial reporting, document understanding, and sustainability reporting. As these systems become integrated into business-critical financial processes, a fundamental question arises: \emph{Can an investment professional trust an LLM in production?} Existing financial benchmarks have demonstrated significant progress in evaluating financial reasoning and question answering capabilities, yet high benchmark performance does not necessarily indicate that a model can reliably support enterprise workflows requiring grounded document understanding, accurate financial computation, regulatory reasoning, and the generation of professional investment deliverables.\cite{revolutionizing2024}

The rapid advancement of LLMs has been accompanied by substantial progress in benchmark development. MMLU established a standardized benchmark for evaluating knowledge and reasoning across diverse academic disciplines.\cite{mmlu2024} MMMU later extended benchmark evaluation to multimodal reasoning tasks,\cite{mmmu2024} while MixEval focused on practical instruction-following and real-world problem solving.\cite{mixeval2024} More recently, SuperGPQA introduced a challenging benchmark for graduate-level reasoning.\cite{supergpqa2025} Building upon these general-purpose benchmarks, finance-specific benchmarks such as PIXIU,\cite{pixiu2023} FinDaBench,\cite{findabench2024} FinTrust,\cite{fintrust2025} and FAITH\cite{faith2025} have evaluated financial question answering, numerical reasoning, financial document understanding, and trustworthiness. Although these benchmarks have significantly advanced financial LLM evaluation, they primarily measure performance on isolated financial tasks and provide limited evidence of whether a model can be trusted in enterprise investment workflows.

Enterprise investment workflows differ substantially from conventional benchmark settings. Preparing investment memoranda, conducting due diligence, performing company valuation, interpreting regulatory disclosures, and generating financial reports require models to integrate information retrieval, document grounding, evidence synthesis, numerical computation, financial reasoning, and domain expertise within a unified workflow rather than solving isolated question answering tasks. Recent benchmark studies such as FinAgentBench demonstrate that enterprise financial systems require multi-step retrieval, document-grounded reasoning, and evidence synthesis across heterogeneous financial documents, highlighting the limitations of isolated task evaluation. Similarly, methodological studies have emphasized the importance of workflow-oriented evaluation frameworks capable of assessing diverse enterprise financial capabilities under standardized protocols.\cite{finagentbench2025,methodological2025}

These limitations motivate four research hypotheses that determine whether an LLM is suitable for enterprise investment workflows. First, responses must remain grounded in enterprise financial documents and supporting evidence rather than hallucinating unsupported information (\emph{Grounding and Trust}). Second, models must perform accurate end-to-end financial computations across realistic investment analyses (\emph{Financial Computation}). Third, enterprise deployment requires reliable reasoning over jurisdiction-specific financial regulations and accounting standards, particularly within the Indian financial ecosystem (\emph{India-specific Financial Expertise}). Finally, beyond answering isolated questions, models must generate complete enterprise deliverables such as investment memoranda, due diligence reports, valuation summaries, and regulatory analyses (\emph{Deliverable Readiness}). Existing financial benchmarks evaluate portions of these capabilities but do not provide a unified framework for systematically assessing all four within realistic enterprise workflows.

To address these limitations, we propose a workflow-oriented benchmark engineering methodology designed to evaluate these four hypotheses through realistic enterprise investment workflows rather than isolated financial tasks. The framework is built upon the \textbf{VAIA Financial Corpus}, a benchmark-oriented financial knowledge repository organized around seven enterprise capability categories: Domain Knowledge, Enterprise Knowledge, Financial Reasoning, Workflow Understanding, Content Generation, Continuous Learning, and Enterprise AI Deployment. Within each category, benchmark instances are further organized into finance and investment-related capabilities, so that a category such as Domain Knowledge is measured not as a single undifferentiated score but through named capabilities such as accounting standards fluency, Indian regulatory grounding, and ESG and sustainability frameworks. The benchmark integrates standardized benchmark generation, structured benchmark instances, standardized prompting strategies, automatic evaluation, and LLM-assisted judgment to enable consistent, reproducible, and comprehensive assessment across heterogeneous enterprise financial domains. Finally, we validate the benchmark using multiple state-of-the-art LLMs, providing researchers and enterprises with a standardized framework for evaluating the production readiness of Finance Vertical LLMs.

This paper makes the following contributions:

\begin{itemize}
    \item A workflow-oriented benchmark framework is introduced for evaluating Finance Vertical LLMs across seven enterprise capability categories and their constituent finance and investment-related capabilities, with emphasis on the production-critical capabilities enterprise investment workflows demand.

    \item We develop the \textbf{VAIA Financial Corpus}, a benchmark-oriented financial knowledge repository, together with a standardized benchmark engineering methodology integrating benchmark generation, prompting strategies, and complementary multi-stage assessment techniques.

    \item We validate the benchmark across multiple state-of-the-art LLMs and demonstrate its effectiveness in identifying domain-specific strengths, limitations, and performance differences while systematically evaluating production readiness for enterprise financial applications.
\end{itemize}

\section{Related Work}

Benchmark dataset development for evaluating LLMs, spanning both general-purpose and domain-specific tasks, has advanced considerably over the past several years. Existing studies have introduced diverse benchmark datasets and evaluation methodologies to assess reasoning ability, factual knowledge, instruction-following capabilities, and domain expertise. In the financial domain, several benchmarks have further extended these efforts by introducing evaluation datasets and methodologies for financial question answering, numerical reasoning, document understanding, investment analysis, regulatory reasoning, trustworthy financial AI, and, more recently, sustainability-related financial applications. This section reviews the benchmark studies and evaluation methodologies that most directly motivate the benchmark framework.

\subsection{General LLM Evaluation Benchmarks}

The rapid advancement of LLMs has driven the development of benchmark datasets for systematically evaluating model capabilities across a broad spectrum of reasoning and language understanding tasks. Early benchmark efforts primarily focused on assessing factual knowledge, reasoning ability, language understanding, and instruction-following capabilities using standardized evaluation protocols. MMLU established one of the earliest comprehensive benchmarks for evaluating knowledge and reasoning across multiple academic disciplines \cite{mmlu2024}. MMMU pushed this further into multimodal territory, pairing textual with visual understanding tasks \cite{mmmu2024}, and as models kept improving, MixEval \cite{mixeval2024} and SuperGPQA \cite{supergpqa2025} raised the bar again with more realistic interactions, harder reasoning, and expert-level questions. Between them, these efforts settled on evaluation methodologies that most LLM work now treats as standard.

More recent benchmarking work has moved past a single accuracy number, instead breaking performance down into reasoning, comprehension, instruction following, response quality, robustness, and generalization. That finer-grained view is arguably why these benchmarks stuck: they let researchers compare models on a common basis while still pushing development toward stronger reasoning and problem-solving.

None of this, however, was built with enterprise finance in mind. Financial professionals spend their days on document analysis, regulatory interpretation, investment research, due diligence, financial reporting, sustainability reporting, and evidence-based reasoning across sources that rarely resemble a clean benchmark question. A model can top the general leaderboards and still be a poor fit for that kind of work, which is exactly why a finance-specific evaluation approach is needed rather than a repurposed general one.


\subsection{Financial LLM Evaluation Benchmarks}

With the increasing adoption of LLMs in enterprise finance, numerous benchmark datasets have been proposed to evaluate domain-specific capabilities beyond general language understanding. Unlike general-purpose LLM benchmarks, financial benchmark datasets assess financial knowledge, document understanding, numerical reasoning, regulatory interpretation, investment analysis, and decision-support capabilities required in enterprise financial applications. As LLMs have evolved from conversational assistants to enterprise decision-support systems, benchmark development has similarly progressed from evaluating isolated question-answering tasks toward assessing increasingly complex financial reasoning, document-centric analysis, and workflow-oriented enterprise applications \cite{pixiu2023,finben2024,findabench2024,investorbench2025}.

Recent benchmark studies have placed considerable emphasis on evaluating the trustworthiness and reliability of financial LLMs by measuring their ability to generate responses grounded in authoritative financial evidence. Enterprise financial workflows rely heavily on annual reports, regulatory filings, research reports, sustainability disclosures, and policy documents, where factual consistency, evidence traceability, and retrieval quality are essential for supporting investment and compliance decisions. Consequently, several benchmark datasets have introduced evaluation methodologies that assess evidence attribution, factual consistency, hallucination resistance, retrieval effectiveness, and document-grounded reasoning \cite{fintrust2025,faith2025,fintruthqa2026,finnli2025,systematic2024}. This body of work pushed financial AI toward evidence-supported reasoning instead of answers pulled purely from parametric memory, which matters, but it still treats grounding as something to test in isolation. What it does not show is whether that same grounding holds up across a full enterprise workflow, investment research feeding into due diligence feeding into regulatory compliance and reporting, rather than a single self-contained question. Testing exactly that is the point of the \emph{Grounding and Trust} hypothesis (H1) in this work.

A separate requirement for enterprise finance is getting the numbers right. Analysts spend much of their time on financial statements, valuation metrics, portfolio performance, risk figures, and numerical information scattered across several documents at once, so a handful of benchmarks have added financial calculations, numerical reasoning, multi-step quantitative work, and mathematical consistency checks to their evaluation scope \cite{financeqa2025,findabench2024,xfinbench2025,fintradebench2026}. That has moved the needle on computational assessment, but it is still largely one quantitative task at a time; there is little examination of how numerical reasoning holds up once it has to interact with document understanding, context, and evidence-based decisions inside one connected workflow. That is the gap the \emph{Financial Computation} hypothesis (H2) is built to close.

Another important consideration for enterprise deployment is the ability of financial LLMs to operate within jurisdiction-specific regulatory environments. Most existing financial benchmark datasets have been developed using globally available financial resources and predominantly evaluate financial knowledge across international markets. Although such benchmarks offer useful signal on general financial reasoning, they leave country-specific regulatory frameworks governing enterprise financial operations largely uncovered. Indian financial institutions must routinely work with rules from multiple regulators and statutes at once: capital-markets regulations from the Securities and Exchange Board of India (SEBI), banking regulations from the Reserve Bank of India (RBI), accounting requirements under the Indian Accounting Standards (Ind AS), corporate-law obligations under the Companies Act, and cross-border transaction rules under the Foreign Exchange Management Act (FEMA), on top of their own organization-specific compliance requirements. Although regulatory reasoning has received increasing attention in recent studies, these jurisdiction-specific contexts remain underrepresented in existing benchmark datasets, limiting the systematic evaluation of Finance Vertical LLMs for enterprise financial applications in India \cite{regulatory2025,compliance2019,simplifying2025,responsible2025}. This gap directly motivates the \emph{India-specific Financial Expertise} hypothesis (H3) evaluated in this work, and the inclusion of comprehensive India-specific financial knowledge within the \textbf{VAIA Financial Corpus}.

As LLMs get pulled deeper into day-to-day financial operations, benchmark design has had to follow, moving away from isolated reasoning tests toward something closer to how these systems are actually used: supporting investment research, due diligence, valuation, reporting, sustainability assessment, credit analysis, and client deliverables. A few recent benchmarks reflect that shift, adding agent-oriented reasoning, collaborative task execution, and workflow-style scenarios \cite{investorbench2025,finagentbench2025,agentboard2024,fincon2024,tasks2026}. Even so, they still tend to grade the intermediate reasoning steps rather than the thing an analyst would actually hand to a client, so a good score does not tell you much about whether the final deliverable is complete, consistent, or usable. That's the gap the \emph{Deliverable Readiness} hypothesis (H4) is meant to address.

Collectively, these benchmark studies have substantially advanced the evaluation of financial LLMs by introducing standardized methodologies for assessing financial knowledge, grounded reasoning, quantitative analysis, document understanding, regulatory interpretation, and workflow-oriented tasks. However, existing benchmarks generally evaluate these capabilities independently or within limited application settings, and, as detailed above, each of the four gaps identified, evidence traceability across full workflows, computation integrated with document understanding, jurisdiction-specific regulatory coverage, and deliverable-level quality assessment, maps directly onto one of the four research hypotheses (H1--H4) evaluated in this work. No existing benchmark provides a unified evaluation framework that simultaneously assesses grounded reasoning, enterprise-scale financial computation, jurisdiction-specific financial expertise, and deliverable readiness under a standardized and reproducible evaluation protocol \cite{evaluation2025,benchmark2025,reproducible2024}. The benchmark engineering methodology developed to address these four gaps is presented in the following section.

\section{Proposed Benchmark}
\subsection{Framework Overview}

The benchmark is designed to evaluate whether Finance Vertical LLMs can reliably support enterprise financial workflows rather than isolated question-answering or reasoning tasks. As discussed in Section~I, the benchmark is organized around four research hypotheses that evaluate (H1) grounding and trust, (H2) financial computation, (H3) India-specific financial expertise, and (H4) deliverable readiness. Rather than scoring capabilities one at a time, the methodology looks at the whole enterprise workflow a real financial task would require, under conditions held constant across models.

\begin{figure*}[!t]
    \centering
    \includegraphics[width=\textwidth]{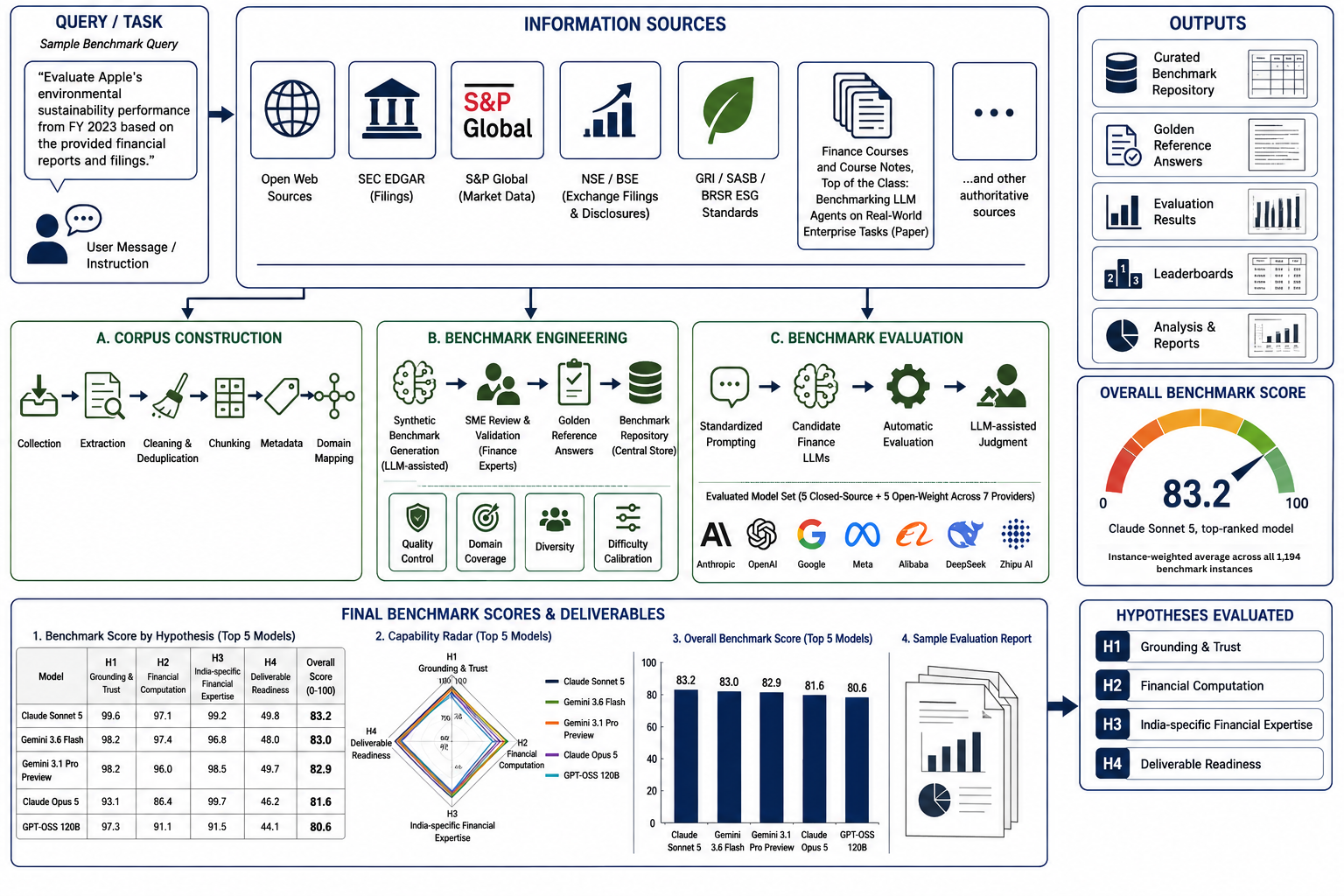}
    \caption{Overall methodology of the VAIA Finance Readiness Benchmark.}
    \label{fig:Figure_paper}
\end{figure*}

Figure~\ref{fig:Figure_paper} lays out the methodology end to end. The important design choice here is that construction and evaluation are kept strictly apart, every model sees the same instances, the same prompting, the same criteria, so that when scores differ, it is because the models differ, not because the benchmark treated them differently.

Everything starts with the \textbf{VAIA Financial Corpus}: a repository of authoritative enterprise financial material organized around the seven capability categories from Section~I. Synthetic generation and SME validation turn that corpus into benchmark instances, each carrying a golden reference answer, supporting evidence, and metadata, and all of it lives in one centralized repository so every model draws from the same pool.

At evaluation time, prompts come straight out of that repository and go to each model under identical conditions. Responses are then graded in two stages: automatic evaluation handles anything with a deterministic answer, and an LLM judge handles the rest, comparing against the same SME-calibrated golden answers either way. Between the two stages, the pipeline touches financial reasoning, factual consistency, numerical correctness, contextual grounding, domain expertise, and production readiness.

What comes out the other end is a set of benchmark scores, hypothesis-level capability breakdowns, model-to-model comparisons, and production-readiness reports, all reproducible because the engineering and the evaluation protocol are both fixed in advance.

The remainder of this section describes each component of the methodology. Section~III-B presents the benchmark architecture, Section~III-C introduces the VAIA Financial Corpus, Section~III-D describes the benchmark generation methodology, and Section~III-E presents the standardized prompting strategy for fair and reproducible model evaluation.

\subsection{Benchmark Architecture}

Rather than representing a software system, the benchmark architecture organizes the five stages introduced in Section~III-A, corpus construction, benchmark generation, standardized prompting, technical evaluation, and score aggregation, as a sequential pipeline and makes explicit which research hypothesis each stage is designed to produce evidence for.

Corpus construction (Section~III-C) establishes the evidence required for grounded financial reasoning and domain expertise, primarily supporting H1 and H3. Benchmark generation (Section~III-D) converts that evidence into standardized instances with curated golden reference answers, extending this support to H4 by encoding production-ready deliverable expectations directly into each instance. Standardized prompting (Section~III-E) contributes no domain evidence of its own; its role is methodological, holding the interaction settings constant across all four hypotheses so that differences in benchmark results are not attributable to prompt engineering. Technical evaluation (Sections~V-C and~V-E) is the stage at which all four hypotheses are actually scored, since automatic evaluation and LLM-assisted judgment are applied uniformly to every benchmark instance regardless of which hypothesis it targets.

\subsection{VAIA Financial Corpus}

The VAIA Financial Corpus was developed to provide a reliable knowledge foundation for constructing enterprise-oriented financial benchmarks. Existing financial datasets are typically designed for specific downstream tasks such as question answering, document classification, or information extraction, making them insufficient for evaluating the diverse workflows encountered in real-world financial organizations. The corpus addresses this limitation by organizing authoritative financial knowledge into a benchmark-oriented repository that supports standardized benchmark engineering across multiple enterprise financial applications.

As shown in Figure~\ref{fig:Figure_paper}, the corpus forms the first stage of the benchmark methodology. Rather than organizing documents by source or format, the corpus is structured around enterprise financial workflows commonly performed by investment firms, financial institutions, and advisory organizations. These workflows include company valuation, financial modeling, due diligence, investment committee evaluation, regulatory compliance, market research, financial reporting, document-grounded analysis, and quantitative financial computation. Sustainability is incorporated as one of the supported financial domains alongside these broader enterprise workflows.

The corpus is curated from authoritative enterprise financial sources and organized into capability-specific benchmark collections, one for each of the seven enterprise capability categories, with each category further broken down into finance and investment-related capabilities. Each collection captures domain knowledge, regulatory guidance, enterprise practices, and supporting financial evidence required to construct realistic benchmark instances. Organizing knowledge in this manner enables the benchmark to evaluate grounded financial reasoning, India-specific financial expertise, and production-oriented financial tasks using consistent domain knowledge.

Each benchmark collection is transformed into standardized benchmark instances through the benchmark engineering pipeline. Every benchmark instance contains an enterprise financial scenario, benchmark question, supporting evidence, curated golden reference answer, benchmark variants, and structured evaluation metadata. Additional information, including grounded document chunks, retrieval context, acceptable answers, and benchmark-specific annotations, is preserved where required to maintain traceability between benchmark questions and their supporting financial evidence.

The VAIA Financial Corpus directly supports the evaluation objectives of the benchmark. By providing authoritative supporting evidence for every benchmark instance, the corpus enables assessment of H1, H3 and H4. Together, the corpus establishes the knowledge foundation required for standardized benchmark construction and consistent evaluation across all candidate Finance Vertical LLMs.

\subsection{Benchmark Generation Pipeline}

The Benchmark Generation Pipeline takes the \textbf{VAIA Financial Corpus} and turns it into standardized benchmark instances for evaluating Finance Vertical LLMs. The key goal of the Benchmark Generation Pipeline is to generate benchmark instances that will evaluate the four research hypotheses consistently, independent of the candidate models. This separation of benchmark generation and model evaluation allows all candidate models to be evaluated against the same benchmark instances, evidence, and evaluation process, allowing for unbiased comparison among the diverse set of enterprise financial tasks.

The benchmark generation starts with the selection of financial knowledge from the VAIA Financial Corpus, where collections of benchmarks are organized according to enterprise financial workflows. Enterprise financial workflows consist of activities like company valuation, financial modeling, due diligence, regulation compliance, investment analysis, financial reporting, and quantitative financial computation. Enterprise scenarios are selected from authoritative financial literature, regulatory literature, corporate disclosures, market reports, and other financial sources.

\subsubsection{Synthetic Benchmark Generation}

Instead of generating benchmark instances by hand, the method uses synthetic benchmark generation for generating a diverse set of benchmark instances from the curated financial knowledge. Different LLMs are used to generate enterprise financial scenarios, benchmark questions, benchmark variants, evidence, and curated golden reference answers to keep the financial context of the underlying source material. Using multiple LLMs decreases dependence on the reasoning style of a particular model and increases the diversity of enterprise scenarios, financial tasks, and question formulation in the benchmark. Such an approach helps to systematically cover financial reasoning, numerical computations, regulation interpretation, document-grounded analysis, and production of financial deliverables that are needed to test the four research hypotheses.

\subsubsection{SME Validation}

All the synthetic benchmark instances then go through SME validation before becoming part of the benchmark repository. Financial experts review every benchmark instance to make sure of factual correctness, compliance with the regulations, enterprise realism, completeness of curated golden reference answers, relevance of the supporting evidence, and overall deliverable quality. Ambiguous benchmark questions, inconsistent financial terminology, unsupported reference answers, and duplicate benchmark instances are adjusted or removed during this process.

\subsubsection{Benchmark Repository}

Validated benchmark instances, along with all the necessary documentation of benchmark development, benchmark variants, gold standard benchmark solutions, and metadata for evaluation purposes, are stored in a benchmark repository. This repository is the source of prompt generation used in models' evaluation. As a result, each of the candidate models is evaluated using the same benchmark set under identical experimental conditions. Keeping benchmark development and model evaluation separate helps reduce experimental bias.

Therefore, the \textbf{Benchmark Generation Pipeline} provides a standardized approach to building enterprise financial benchmarks. The use of authoritative financial knowledge, synthetic benchmark generation, SME validation, and a benchmark repository makes it possible to build a reliable framework for evaluating Finance Vertical LLMs.

\subsection{Standardized Prompting Strategy}

The benchmark will use a standardized prompting technique that guarantees uniformity of evaluation of all candidate Finance Vertical LLMs. The goal of the prompting technique is not to enhance model capabilities but to create a uniform evaluation scenario in which benchmarking performance varies only with the model's own capabilities. Each benchmark instance stored in the benchmark repository is translated into a standardized prompt through the application of a unified structure and settings of prompt execution for each model being benchmarked.

Each prompt is produced based on the corresponding benchmark instance that includes the enterprise financial task, supporting financial context, benchmark question, and task-specific instructions. Based on the particular type of benchmark, the financial context includes financial statements, annual reports, regulatory filings, due diligence reports, investment memoranda, market research materials, valuation reports, and any other financial evidence compiled in the \textbf{VAIA Financial Corpus}.

Model prompting optimization is purposely avoided all through the benchmark process. Any form of prompting engineering for the models under consideration, prompt tuning, and manual prompt engineering is not done during the evaluation process. This means that all the candidate models are subjected to the same benchmarking process, evidence, prompt template, and execution environment. Therefore, any variance in the performance of the models is due to the capability of the models and not because of the prompts.

For all benchmark instances, the same prompt template is applied. The prompt template comprises the enterprise financial task, financial evidence, benchmark questions, and task instructions. While the financial scenarios are different for each benchmark instance, the structure of the prompt remains the same all through.

The technique of prompting is deliberately isolated from the process of benchmark assessment. The process of prompt generation has the sole purpose of presenting the standardized financial tasks of the enterprise to the candidate models, while the benchmark assessment is done separately using the Technical Evaluation technique. Golden reference answers for the benchmark, benchmark variations, assessment labels, and benchmark metadata thus do not go into the prompt but are used for benchmark evaluation alone.

\section{Dataset Construction}
\subsection{Financial and Sustainability Data Sources}

The development of benchmarks starts with the choice of financial information sources, including sustainability-related sources, that realistically reflect enterprise financial workflows. As financial analysis in institutions is based on reasoning with various types of evidence and not only documents, the benchmark instances include heterogeneous, authoritative, and domain-specific financial sources that together provide a realistic information landscape experienced by financial analysts, investments professionals, auditors, compliance professionals, and corporate decision makers. Hence, the purpose of financial information source selection is not to diversify the set of documents used as the input data for benchmarks, but to use the sources that realistically reflect enterprise financial scenarios supported by evidence~\cite{survey2024,finben2024,pixiu2023}.

Unlike the classification of information according to the type of documents, the developed benchmark uses a process-oriented approach in linking financial information with business decisions. The financial information sources, which include annual reports, quarterly reports, financial statements, earnings announcements, and investor presentation documents, have been selected in order to assist enterprise activities such as financial statements analysis, valuation, profitability, and investment research. The regulatory information sources, which consist of accounting and taxation standards, supervisory circulars, and statutory documents, offer the necessary basis to conduct compliance assessments, financial reporting, governance, and regulatory interpretations. Market intelligence, macroeconomics books, industry reports, and financial research enrich corporate disclosures with economic knowledge that will assist in portfolio management, capital budgeting, sector analysis, and strategic investments. The sustainability reports, ESG disclosures, and climate-related financial reports widen the scope of benchmarking into sustainable finance and responsible investment analysis. Information sources should be classified based on enterprise processes so that the benchmarking instances test financial reasoning skills rather than comprehension of individual documents~\cite{xfinbench2025}.

Authoritative information sources were specifically preferred for constructing benchmarks to increase reliability and factual consistency of the benchmarks. Financial decisions in enterprises require traceable, verifiable, and consistent information. Therefore, benchmark construction prefers to use official disclosures from corporations, official government publications, financial regulatory databases, authoritative financial organizations, stock exchange disclosures, and peer-reviewed financial articles while ignoring unofficial or unverifiable information sources. Such approach decreases inconsistency of factual information, removes any ambiguities when building benchmarks, and provides a basis for creating benchmark instances and golden reference answers. Explicit relationships between benchmark instances and information they rely on improve transparency and reproducibility in benchmark development~\cite{reproducible2024}.

In many cases, business financial reasoning will need to combine information from several evidence sources that complement each other, rather than finding answers to a question in a single document. For example, investment analysis might involve a combination of reading financial statements, management discussion and analysis, regulatory disclosures, economic indicators, market research, and sustainability reports before coming up with a financially sound result. In the same way, due diligence, merger and acquisitions analysis, risk assessment for enterprises, and credit analysis require combining quantitative financial information with qualitative regulatory, governance, and operations information. Therefore, benchmark cases are developed using complementary financial information sources testing the model's capabilities in cross-document reasoning and financially informed decision making~\cite{finben2024,xfinbench2025}.

The selected sources of information contribute directly to the hypotheses developed in Section~I of the paper. Corporate disclosures and regulatory information provide the basis for evaluating the trustworthiness of financial reasoning (H1). Financial statements, valuations, financial data, and market information provide a basis for a robust assessment of financial computations and analysis skills (H2). Indian accounting standards, taxations, regulatory information within the country, and country-specific financial sources provide a basis for the systematic evaluation of country-specific financial skills (H3). Corporate reporting, investment memoranda, due diligence reports, sustainability reports, and strategic financial analyses provide the basis for the assessment of professional outputs expected in institutional financial processes (H4). The combination of all of these process-based and authoritative information sources provides the basis for constructing benchmark cases.

\subsection{Corpus Collection and Preprocessing}

The creation of the VAIA Financial Corpus was conducted through document collection on financial issues, including sustainability-related issues, from the sources of information mentioned in Section~IV-A. Instead of gathering as many documents as possible, the purpose of the corpus creation is to create a knowledge base which represents the actual information that is commonly used in financial analysis, investment research, compliance, accounting, taxation, risk management, and sustainability reporting in various enterprise workflows so as to generate benchmark instances which can test real-life financial reasoning and not answer questions~\cite{survey2024,finben2024,pixiu2023}.

To make sure of complete coverage of the domain, documents have been gathered from all the benchmark domains which include corporate financial reporting, regulation and law, capital markets, macroeconomics, banking, insurance, private equity, venture capital, portfolio management, ESG, sustainability finance, and other specialized financial areas. In order to achieve this, different information sources like corporate disclosures, regulatory documents, accounting literature, financial research, market intelligence, sustainability reports, and government documents have been included in the corpus~\cite{survey2024,xfinbench2025,esgenius2025}.

Each of these pieces of evidence was chosen following certain pre-defined standards of quality. Specifically, a document needs to be authored by an authoritative entity; be related to business financial processes; contain comprehensive and verifiable information; and be connected to one or several domains of benchmarks. Preferably, these documents should be official papers, which were published by government agencies, regulators, stock markets, financial entities, standard setters, and publicly traded companies. These criteria guarantee that benchmarks are created based on reliable financial evidence~\cite{fintrust2025,reproducible2024}.

After the gathering of these documents, a quality filtering was applied prior to the benchmark creation. Duplicate documents, non-comprehensive, outdated, corrupted, and documents with not enough financial information were excluded from the pool of evidence. In case several versions of the same document were collected, only the most authoritative and comprehensive version was kept. Other control checks were applied to ensure document integrity and uniformity of quality across different sources of information. Instead of being a preprocessing step for the model training, these filtering steps aimed at improving the reliability and consistency of the benchmark itself~\cite{reproducible2024,benchmark2025,survey2025}.

The construction of the benchmark follows an explicit design where authoritative sources are favored over unofficial content. Financial decisions made within enterprises must be backed by verifiable evidence since they involve investment suggestions, compliance reviews, valuation reports, financial statements, and strategic financial decision-making. Utilizing official enterprise disclosure, regulatory documents, accounting principles, sustainable practices, and financial literature ensures factual consistency and eliminates ambiguities during benchmark construction. Benchmark instances are designed to test a system's ability to reason over credible financial evidence rather than invalid information~\cite{fintrust2025,financeqa2025}.

The resulting corpus spans finance broadly, including sustainability-related fields, while still meeting the quality standards required to build a benchmark. Combining relevant enterprise documents with a deliberate selection strategy produces a reliable corpus that can support benchmark instances covering financial reasoning, numerical analysis, regulatory interpretation, sustainability issues, and professional finance deliverables. The validated corpus is then categorized by enterprise financial workflow, as described in the next subsection.

\subsection{Financial and Sustainability Domain Organization}

After corpus collection and filtration of low-quality documents, the valid documents have been systematically classified into a workflow-based taxonomy encompassing enterprise financial domains, including sustainability-related domains. As opposed to organizing the documents based on where they originate from, what type of publication they are, or what type of document they are, the taxonomy organizes the body of knowledge based on the functions of the workflows that are carried out by financial experts. This classification helps benchmark instances assess practical enterprise reasoning through the application of the information available in financial documents during decision-making processes~\cite{survey2024,finben2024}.

The benchmark taxonomy is organized into seven enterprise capability categories that encompass the entirety of enterprise financial practices: Domain Knowledge, Enterprise Knowledge, Financial Reasoning, Workflow Understanding, Content Generation, Continuous Learning, and Enterprise AI Deployment. Each category is broken down further into finance and investment-related capabilities. \emph{Domain Knowledge} covers accounting standards fluency across GAAP, IFRS, and Ind AS, private-markets terminology and deal structures, debt and credit market conventions, Indian regulatory grounding under SEBI, RBI, and BRSR, and ESG and sustainability frameworks. \emph{Enterprise Knowledge} covers grounding in a firm's own data room and virtual data room material, CRM and relationship memory, a historical deal-precedent library, internal playbooks and house style, and institutional memory of stated preferences. \emph{Financial Reasoning} covers three-statement linkage checks, DCF and LBO construction and audit, comparable-company and precedent-transaction analysis, covenant compliance testing, and working-capital and debt-schedule deviation auditing. \emph{Workflow Understanding} covers deal screening and origination, diligence workflows, investment-committee memo workflow, portfolio monitoring cycles, the sell-side process, and the ESG reporting cycle. \emph{Content Generation} covers drafting investment-committee memos and due-diligence reports, CIMs, teasers, and management presentations, company profiles and tear sheets, and consolidated client and LP reporting. \emph{Continuous Learning} covers learning from analyst corrections, updating from new filings and regulatory change, feedback loops from deal outcomes, per-firm fine-tuning, and memory of preferences and house conventions. Finally, \emph{Enterprise AI Deployment} covers data-room-first deployment, single-tenant and siloed environments, on-prem and air-gapped deployment options, granular RBAC and audit logging, integration with internal tools, and enterprise certifications such as SOC2, ISO 27001/42001, the EU AI Act, and India's DPDP Act. Such an organization ensures that the benchmark covers all the knowledge required for enterprise financial workflows, including sustainable finance applications~\cite{pixiu2023,xfinbench2025,esgenius2025}. Sustainability is deliberately not confined to a single category: ESG and sustainability frameworks and the ESG reporting cycle appear as capabilities within Domain Knowledge and Workflow Understanding respectively, so that sustainable finance is evaluated as it actually arises in enterprise workflows rather than as an isolated add-on domain.

Whereas existing benchmarking efforts are task-based in nature and only consider isolated tasks or datasets, the benchmark uses workflow-based organization which aligns well with real financial practice. In enterprise financial analysis, there are cases where the need arises for drawing on information across several categories and not reasoning in one single category. For instance, the evaluation of an acquisition might entail financial analysis, valuation models, deal-structuring conventions, regulatory grounding, tax implications, sustainability concerns and risk considerations among others. The taxonomy allows for instances of the benchmark to assess cross-category reasoning, which is more reflective of real-world enterprise financial decisions~\cite{financeqa2025,finben2024,survey2024}.

\begingroup
\setlength{\intextsep}{6pt plus 2pt minus 2pt}
\begin{figure}[H]
    \centering
    \includegraphics[width=0.84\columnwidth]{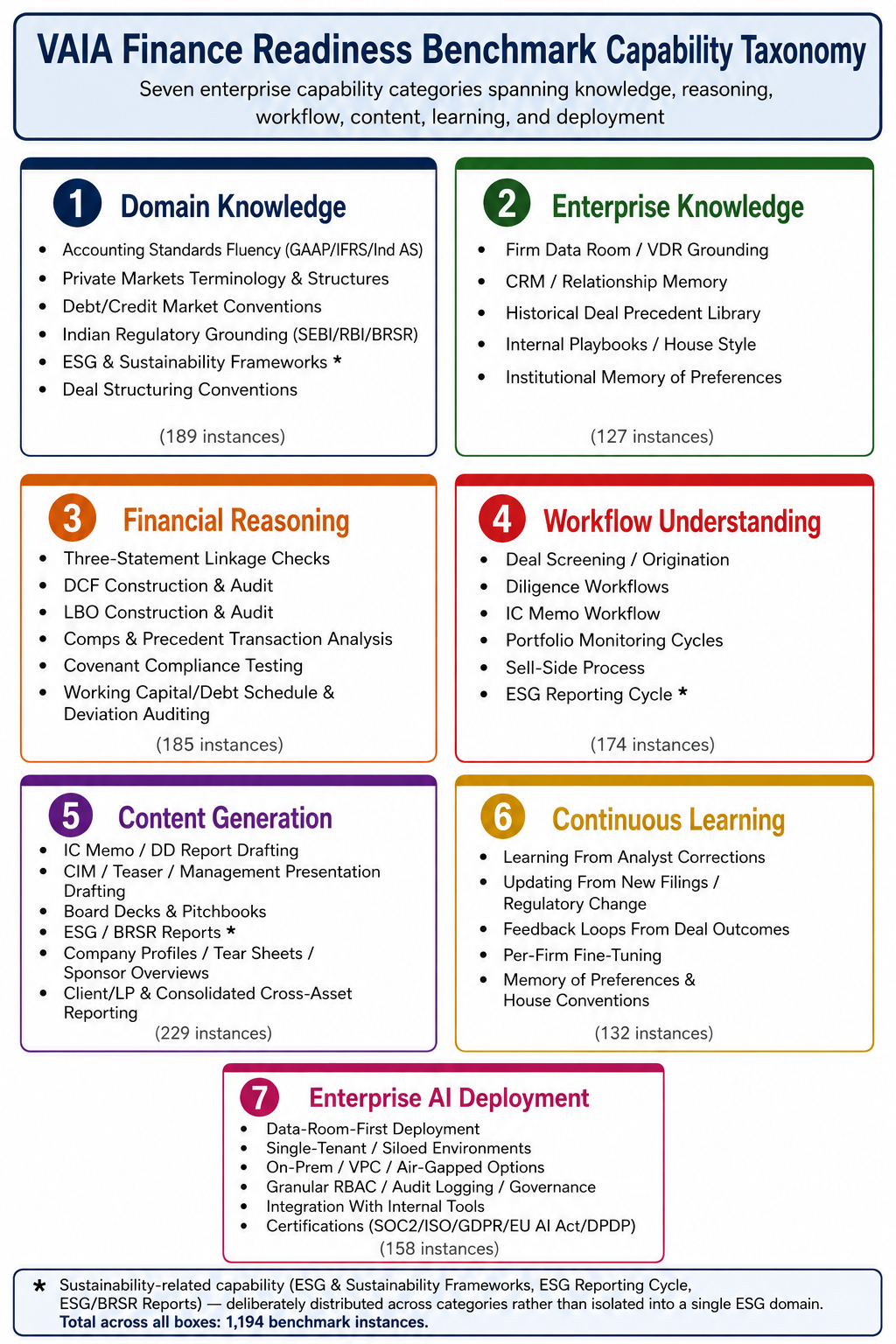}
    \caption{Capability taxonomy of the VAIA Finance Readiness Benchmark.}
    \label{fig:taxonomy}
\end{figure}
\endgroup

Figure~\ref{fig:taxonomy} shows the capability taxonomy used in the benchmark. The benchmark capabilities are arranged into the seven high-level categories above, with each category consisting of several finance and investment-related capabilities which together constitute a particular enterprise workflow. This ensures adequate coverage while allowing for specialization at the same time. Table~\ref{tab:taxonomy_counts} reports the resulting benchmark instance counts per category, totaling 1,194 benchmark instances across the seven categories.

\begin{table}[H]
\centering
\caption{Benchmark Taxonomy: Categories and Instance Counts}
\label{tab:taxonomy_counts}
\scriptsize
\setlength{\tabcolsep}{6pt}
\begin{tabular*}{\columnwidth}{@{\extracolsep{\fill}}lr@{}}
\toprule
\textbf{Capability Category} & \textbf{Instances} \\
\midrule
1. Domain Knowledge & 189 \\
2. Enterprise Knowledge & 127 \\
3. Financial Reasoning & 185 \\
4. Workflow Understanding & 174 \\
5. Content Generation & 229 \\
6. Continuous Learning & 132 \\
7. Enterprise AI Deployment & 158 \\
\midrule
Total & 1{,}194 \\
\bottomrule
\end{tabular*}
\end{table}

The organized taxonomy is the starting point for constructing benchmarks. All benchmarks are mapped to one category and one constituent capability from the taxonomy thereafter, allowing for balanced representation across categories and a detailed evaluation of model capability across enterprise financial processes, including sustainability-related processes. This also makes it easier to analyze the performance by capability and extend benchmarks in the future.

\subsection{Benchmark Instance Construction}

After corpus creation and domain organization through workflow perspective, the enterprise documents are converted into standardized benchmark instances, which correspond to realistic financial analysis tasks. Contrary to traditional financial benchmarks, which mainly include question--answer pairs, the introduced benchmark models fill the gap left by financial benchmarks through the combination of financial tasks along with evidence, criteria for evaluation, and validated reference answers. The described approach guarantees that all benchmark instances incorporate not only the necessary information for the purpose of model evaluation but also the context needed for professional financial reasoning. Benchmarking approaches in recent financial LLM benchmarks can serve as an example of such evaluation techniques~\cite{finben2024,pixiu2023,xfinbench2025}.

\begin{figure}[H]
    \centering
    \includegraphics[width=1.0\columnwidth]{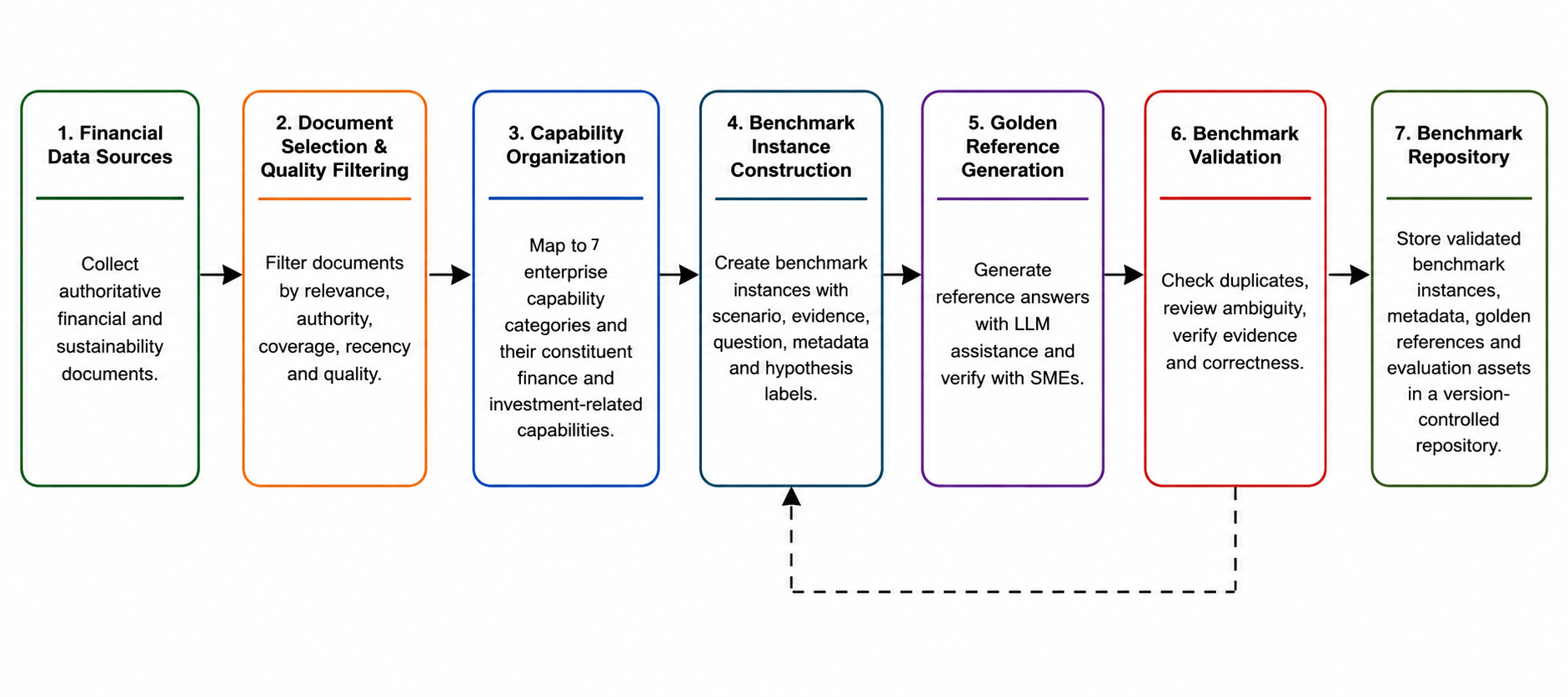}
    \caption{Overall workflow for constructing the VAIA Finance Readiness Benchmark.}
    \label{fig:benchmark_pipeline}
\end{figure}

The whole process of benchmark creation is represented in Figure~\ref{fig:benchmark_pipeline}. As soon as the authoritative financial documents are collected and organized according to enterprise workflows, benchmark instances are created using a benchmark evaluation pipeline including benchmark instance creation, golden reference generation, benchmark validation, and benchmark repository integration. This modularity also makes it possible to easily extend the benchmark with more enterprise workflows and financial domains without modifying the evaluation methodology.

A benchmark instance is conceived as an evaluation card that covers a comprehensive enterprise finance task rather than a stand-alone question. It comprises a benchmark identifier, enterprise workflow, financial domain, benchmark prompt, evidence, golden reference answer, evaluation criteria, and source citations, as summarized in Table~\ref{tab:benchmark_schema}. The benchmark prompt refers to a realistic enterprise finance task encountered in the course of investment analysis, and evidence refers to the connection between the enterprise finance task and one or several credible financial documents in the VAIA Financial Corpus. The golden reference answer denotes the expected answer that will be evaluated, and the evaluation criteria are the checklist employed for consistent evaluation of the output answers of language models. It also helps maintain source citations for each benchmark instance.

\begin{table}[!t]
\caption{Benchmark Instance Schema}
\label{tab:benchmark_schema}
\centering
\begin{tabular}{p{3.0cm}p{4.8cm}}
\toprule
\textbf{Field} & \textbf{Description} \\
\midrule
Benchmark Identifier & Unique identifier assigned to each benchmark instance. \\
Enterprise Workflow & Enterprise finance workflow represented by the benchmark instance. \\
Financial Domain & Financial domain associated with the benchmark task. \\
Benchmark Prompt & Enterprise finance task presented to the evaluated model. \\
Evidence & Supporting financial documents from the VAIA Financial Corpus. \\
Golden Reference Answer & Validated reference answer used for evaluation. \\
Evaluation Criteria & Checklist used for consistent assessment of model responses. \\
Source Citations & References linking the benchmark instance to authoritative source documents. \\
\bottomrule
\end{tabular}
\end{table}

Unlike conventional financial question-answering benchmarks, each instance here is built to test the benchmark's motivating hypotheses against a realistic enterprise finance use case. Tasks accordingly probe evidence-based reasoning over enterprise documents, multi-step financial computation, understanding of Indian financial regulations, and the generation of professional investment artifacts such as investment memoranda, due diligence reports, portfolio analysis reports, and financial summaries. A benchmark instance therefore tests more than answer accuracy: it also tests whether the model can produce reliable, context-aware, decision-supporting output in line with an actual investment process, keeping benchmark construction directly aligned with the enterprise evaluation goals of the VAIA Finance Readiness Benchmark.

To ensure a consistent evaluation of all benchmark instances, every instance uses a unified evaluation scheme. The standardized benchmark representation allows the same enterprise context, supporting evidence, evaluation criteria, and reference answer to be supplied to every evaluated model. The relevant metadata can be used for a more fine-grained analysis of enterprise workflows, financial areas, reasoning skills, and benchmark hypotheses while simplifying benchmark management and scalability. This standardized representation improves benchmark reproducibility and enables systematic comparison across diverse enterprise financial tasks~\cite{reproducible2024,benchmark2025_a}.

\subsection{Golden Reference Answer Generation}

Each benchmark instance is accompanied with a golden reference answer which is considered the definitive target for evaluation when conducting the benchmark. In contrast to existing financial question-answer benchmarks where factual and brief answers are provided, the benchmark produces reference answers that are of enterprise quality, backed up by relevant financial documents, and characteristic of professional investment deliverables. These reference answers set the evaluation standard while retaining all the financial reasoning, numerical accuracy, and context interpretation typical of enterprise finance work processes.

The generation of golden references starts after the preparation of benchmark instances along with the corresponding enterprise workflow, benchmark prompt, and financial documents found in VAIA Financial Corpus. Initially, an LLM is used to produce a draft answer to the benchmark prompt using the reasoning over the prompt and retrieved documents. The use of AI-assisted generation aims at accelerating benchmark creation, providing consistency across benchmark instances, and producing a complete answer to the benchmark task related to the financial concepts, numbers interpretation, and supporting documents. These drafts created with the help of AI are never used directly as golden reference answers but only as the first version of the answers.

The generated drafts are reviewed by SMEs who have knowledge of finance, investment analysis, and compliance. As part of the review process, the reference answer is analyzed in terms of its factual accuracy, completeness, financial logic, numerical correctness, compliance regulations interpretation, and alignment with the evidence. The review process ensures that the answer is a solution to the benchmark prompt at the enterprise level instead of just explaining it generally. Unfounded assumptions, hallucinations, ambiguity, and insufficient financial analysis are removed from the draft answer, whereas any missing calculation and context are added.

Once the SME has refined the draft, every number, term, and claim in it gets checked back against the same authoritative source documents used to build the benchmark, so nothing in the reference answer is left untraceable. Wherever the draft, the retrieved evidence, and the SME's judgment do not line up, the instance goes back for another round, sometimes more than one, until that disagreement is actually resolved rather than papered over.

That verification loop is what separates this approach from benchmarks that just check textual similarity against a fixed answer. A golden reference answer here is closer to a work product than a model answer: it carries the reasoning, the argument, the precision of the calculations, the regulatory grounding, and the format a financial expert would actually hand in. Scoring, correspondingly, is about whether a model's output is reliable and evidence-based enough for an enterprise decision, not about whether it happens to match a fixed string.

\subsection{Benchmark Validation and Quality Assurance}

Each of the benchmark instances goes through a rigorous quality assurance pipeline to be included into the final benchmark. The purpose of such validation process is to make sure that all benchmark instances are factually true, unambiguous, evidential, and fit to measure enterprise finance LLMs. Instead of purely automated preprocessing, the quality of benchmark instances is determined by a number of validation steps where the benchmark prompt, evidence, metadata, and golden reference answer are validated.

The first step of validation is aimed at duplicate detection to exclude any redundancy of benchmark instances and supporting documents. Duplicate prompts, questions that have the same meaning, and redundant evidence are detected and removed in order to increase diversity of benchmark instances and avoid bias of evaluation. In other words, each of the benchmark instances should evaluate some specific financial capability and not the same reasoning pattern.

The next step of validation is ambiguity check, where each of the benchmark prompts is checked for the presence of some clear interpretation, which can be based on the given evidence.

Financial accuracy is confirmed through validation of numeric values, financial jargon, regulation references, financial reasoning, and conclusions from the authoritative source documents. Each benchmark case is checked to ensure that the provided evidence sufficiently supports the golden reference answer. Any conflicts between the prompt, retrieved evidence, and golden reference answer are resolved before the benchmark case is considered valid.

Validation of metadata is done to ensure that all benchmark fields such as enterprise workflow, financial domain, benchmark identification, evidence, evaluation criteria, and source citations are complete and consistent. Validated metadata allows benchmark cases to be organized, replicated, and analyzed at a finer level of detail in terms of workflows, financial domains, and evaluation hypotheses.

Finally, there is the evidence verification stage that involves checking every benchmark case to make sure that evidence used to support the golden reference answer is authoritative, relevant, and traceable to the golden reference answer. All benchmark cases that pass through the three validation stages are added to the final benchmark.

\subsection{Benchmark Statistics}

Benchmark statistics capture the structure and coverage of the benchmark following the benchmark design and validation process. Benchmark statistics reflect the structure of the benchmark and illustrate the diversity of enterprise finance workflows, financial domains, and benchmark evaluation capabilities captured by the dataset.\cite{finben2024,xfinbench2025}

The benchmark will report the total number of benchmark instances as well as the distribution of these instances among enterprise finance workflows and financial domains. Such statistics allow evaluating the coverage of the benchmark and ensuring that all key enterprise finance processes are included in the benchmark. Moreover, domain-level statistics can be used for analyzing model performance on specific financial domains.

Benchmark complexity will be evaluated through categorization of all benchmark instances according to the predetermined levels of benchmark difficulty depending on the required amount of financial reasoning, document understanding, numerical calculations, regulation comprehension, and depth of the reasoning required to solve the benchmark task.

The benchmark will also state the distribution of benchmark variants along with the percentage of AI-aided and SME-verified benchmark instances. Such statistical figures make the process of constructing the benchmark transparent and give users a clear idea of how benchmark instances have been created.

After the last dataset freeze, complete statistics and visualization on workflow distribution, domain distribution, difficulty distribution, benchmark variants, and benchmark composition will be included in the benchmark documentation. These statistics will help to quantitatively characterize the benchmark and enable reproducible evaluations and comparisons between enterprise finance LLMs.\cite{reproducible2024}

\section{Evaluation}
\subsection{Evaluation Setup}

The benchmark applies a standardized evaluation protocol so that results reflect the actual abilities of Finance Vertical LLMs rather than variation in benchmark design, prompting, or evaluation. Since the goal is to measure production readiness, every model is evaluated under identical conditions, with the same instances, prompting process, inference procedure, and evaluation process held constant throughout.

Before the benchmarking process starts, the benchmark repository will be finalized as specified in Section~III-D. The benchmark instance will be represented as a standardized evaluation card comprising the enterprise workflow, financial domain, benchmark prompt, evidence, golden reference answer, evaluation criteria, capability annotations, and benchmark metadata. After the benchmark has been frozen, none of the benchmark instances will be re-created, adjusted, or optimized for individual models, so every candidate model is evaluated against the same benchmark repository.

To avoid prompting-induced variability, every model receives prompts generated from the same template: enterprise task description, financial evidence, context, and task-specific instructions. Prompt engineering, few-shot prompting, prompt tuning, provider-specific optimizations, and manual prompt tweaking are deliberately excluded from the evaluation protocol, so any variation in results reflects the reasoning skill, financial knowledge, grounding ability, and numerical precision of the models themselves rather than the prompts.

Inference is deliberately kept separate from evaluation for every response. Each prompt is sent to the model under fixed inference settings, and the resulting response is saved unmodified before being passed to the technical evaluation pipeline, so no subjective judgment enters at the point of generation.

Nothing about the dataset or the procedure moves once an experiment starts, versions, examples, supporting facts, golden answers, guidelines, annotations, metadata all stay pinned. What counts as a correct answer is decided beforehand, during the SME review described in Section~III-D and Section~IV-E, not on the fly while grading, and every model is measured against that same fixed ground truth through one identical pipeline: prompt, response, automatic check, LLM judgment, aggregate score. If the data or the procedure ever changes, that produces a new benchmark version rather than quietly revising old results.

One distinction worth being explicit about is that benchmark evaluation and technical evaluation are doing different jobs. Benchmark evaluation is about scope, every instance sits under one of H1-H4 and at least one enterprise capability before it is even eligible to be scored. Technical evaluation is about mechanics, the actual pipeline of automated checks and LLM judgment that turns a response into a number against the SME-calibrated ground truth.

Most benchmarks stop at a single number. This one does not: scores start at the instance level and roll up through capability, category, and finally an overall score (Section~V-E), so a model's strengths and weaknesses across enterprise tasks stay visible instead of collapsing into one figure.

\subsection{Evaluated Models}

Testing the benchmark properly meant not leaning on any one lab's models. The ten LLMs selected cut across architectures, reasoning styles, deployment models, and accessibility, proprietary and open-source alike, so the resulting picture of where current LLMs stand is not skewed toward whichever provider happened to be evaluated.

\begin{table}[H]
\centering
\caption{Evaluated LLMs Included in the VAIA Finance Readiness Benchmark}
\label{tab:evaluated_models}
\scriptsize
\setlength{\tabcolsep}{6pt}
\renewcommand{\arraystretch}{1.10}
\begin{tabular*}{\columnwidth}{@{\extracolsep{\fill}}p{2.3cm}p{1.3cm}p{0.9cm}p{2.6cm}@{}}
\toprule
\textbf{Model} & \textbf{Provider} & \textbf{Access} & \textbf{Rationale} \\
\midrule
Claude Opus 5 & Anthropic & Closed & Frontier reasoning, current Anthropic flagship \\[3pt]
Claude Sonnet 5 & Anthropic & Closed & Best speed/intelligence balance in the Sonnet tier \\[3pt]
GPT-4.1 & OpenAI & Closed & Widely deployed enterprise baseline \\[3pt]
Gemini 3.1 Pro Preview & Google & Closed & Frontier reasoning and long-context capability \\[3pt]
Gemini 3.6 Flash & Google & Closed & Fast, cost-efficient frontier-tier model \\[3pt]
Llama 4 Scout 17B & Meta & Open & Frontier open-weight multimodal model \\[3pt]
Qwen3 30B A3B & Alibaba & Open & Strong open-weight mixture-of-experts model \\[3pt]
DeepSeek R1 Distill Qwen 32B & DeepSeek & Open & Distilled reasoning-focused open model \\[3pt]
GPT-OSS 120B & OpenAI & Open & OpenAI's open-weight reasoning model \\[3pt]
GLM 4.7 Flash & Zhipu AI & Open & Fast multilingual open-weight model \\
\bottomrule
\end{tabular*}
\end{table}
The models under test are divided into closed-source and open-source groups in order to facilitate the comparative evaluation of different deployment scenarios. Five closed-source frontier models were evaluated alongside five open-weight models, giving an even split between proprietary and openly deployable systems. The closed-source models were queried directly through each provider's first-party API, while the open-weight models were served through Cloudflare Workers AI, a serverless inference platform, so that all five open models could be evaluated under a comparable managed-inference setting rather than requiring bespoke self-hosted deployments for each architecture.

The models included in the evaluation suite are Claude Opus 5, Claude Sonnet 5, GPT-4.1, Gemini 3.1 Pro Preview, and Gemini 3.6 Flash on the closed side, and Llama 4 Scout 17B, Qwen3 30B A3B, DeepSeek R1 Distill Qwen 32B, GPT-OSS 120B, and GLM 4.7 Flash on the open side. This set is representative of the current generation of frontier and near-frontier LLMs and spans a wide range of parameter counts, reasoning styles, and inference costs, from a 17B open-weight multimodal model to a 120B open-weight reasoning model and multiple proprietary frontier systems. The inclusion of these models makes it possible for the benchmark to test financial reasoning capabilities of models designed to perform different tasks, including general reasoning, agentic tool use, long-context comprehension, and cost-efficient inference.

Three criteria drove the choice of models to be tested. First, the benchmark uses models that were the latest generally available release from each provider at the time of evaluation. Second, the models are chosen from seven different providers, spanning both proprietary and open-weight ecosystems, to avoid potential biases in the evaluation related to a single architecture or training approach. Third, the closed and open groups were deliberately balanced at five models each so that aggregate closed-versus-open comparisons in Section~VI are not an artifact of unequal sample sizes.

The benchmark is designed to remain model-agnostic and scalable. Whenever more general-purpose or finance-oriented LLMs are developed, they can be incorporated into the evaluation framework without requiring any modifications to the benchmark repository, benchmark instances, or evaluation methodology.

\subsection{Evaluation Methodology}

The benchmark uses a two-stage approach to systematically assess responses against the hypotheses introduced in Section~I: automated evaluation for objective facets of financial reasoning, and LLM-driven evaluation for subjective ones, both grounded in the SME-calibrated golden answers and rubrics fixed during benchmark construction. This improves reliability while keeping every instance evaluated consistently.

\begin{figure}[t]
    \centering
    \includegraphics[width=\columnwidth]{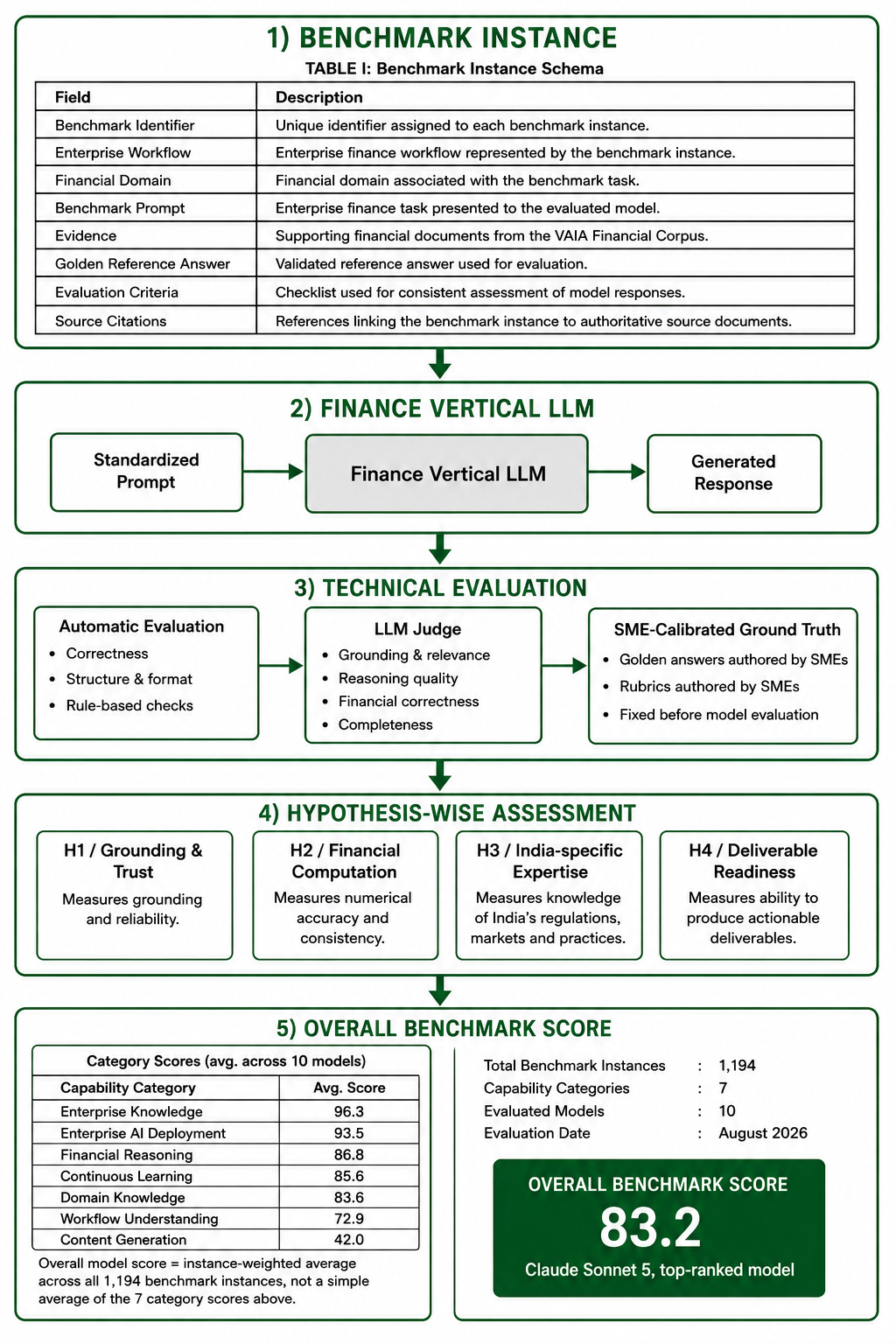}
    \caption{Evaluation methodology of the VAIA Finance Readiness Benchmark.}
    \label{fig:evaluation_methodology}
\end{figure}

First, an instance is selected from the repository; each one comprises the enterprise workflow, financial domain, prompt, evidence, golden reference response, evaluation criteria, capability annotations, and metadata. It is then converted into a prompt following the approach outlined in Section~III-E and given to the model under evaluation, which generates a response that is saved without human intervention or post-processing.

The first phase of the technical evaluation pipeline handles the response's deterministic properties automatically: numerical correctness within a stated tolerance, multiple-choice selection, and short-answer exact matching, based on rules pre-defined for each instance. This keeps scoring consistent across every case that can be checked mechanically.

Instances that cannot be scored deterministically are instead evaluated by an LLM judge, GPT-OSS 120B, which compares the response against the golden reference answer and rubric for reasoning quality, factual accuracy, financial correctness, completeness, and overall answer quality, returning a 0--100 score together with a verdict and a short justification. A dedicated judge model is what makes grading complex financial reasoning at this scale practical at all, and keeping that same judge fixed across every model under test is what keeps the grading standards comparable from one model to the next.

Neither stage invents its ground truth on the fly. SMEs wrote and validated the golden answers and rubrics back at benchmark-construction time (Section~III-D, Section~IV-E), and it is that same fixed, SME-calibrated ground truth that both the automatic checks and the LLM judge score against later.

What separates this from a benchmark that just measures task performance is that every score ties back to one of the four production-critical hypotheses. H1 is checking whether the model actually stays within the provided context instead of hallucinating. H2 is about the numbers, computation, quantitative reasoning, consistency. H3 zeroes in on India specifically: regulation, taxation, accounting principles, market practice, institution-specific reasoning. And H4 asks something different from the other three, not whether the content is correct, but whether it would actually pass as a complete, structured, professional deliverable.

Figure~\ref{fig:evaluation_methodology} shows how that plays out mechanically: selection, prompt creation, inference, automated checks, LLM judgment, all in the same order for every instance. Those per-step outputs then roll up into capability scores per hypothesis, which is what feeds the overall benchmark score in Section~VI-A.

\subsection{Evaluation Metrics}

Most benchmarks hand back one accuracy number, which says little about whether a model is actually usable in practice. Here, the metrics are grouped into the four hypothesis categories from Section~I instead, so a weakness in one specific capability shows up as itself rather than getting averaged away into a single score.
\begin{table}[H]
\centering
\caption{Hypothesis-wise Evaluation Metrics}
\label{tab:evaluation_metrics}
\scriptsize
\setlength{\tabcolsep}{6pt}
\renewcommand{\arraystretch}{1.15}
\begin{tabular}{@{}p{1.9cm}p{3cm}p{2.6cm}@{}}
\toprule
\textbf{Hypothesis} & \textbf{Primary Metrics} & \textbf{Enterprise Objective} \\
\midrule
H1  & Grounding, Context Consistency, Hallucination Resistance, Factual Consistency & Trustworthy evidence-based financial reasoning \\[3pt]
H2 & Numerical Correctness, Financial Computation, Quantitative Reasoning, Computational Consistency & Reliable financial calculations and quantitative analysis \\[3pt]
H3 & Regulatory Correctness, Taxation Knowledge, Accounting Standards, Market-specific Reasoning & Localized financial expertise for Indian workflows \\[3pt]
H4  & Completeness, Professionalism, Actionability, Deliverable Quality & Production-ready enterprise financial deliverables \\
\bottomrule
\end{tabular}
\end{table}

\subsubsection{H1. Grounding and Trust}

H1 asks a simple question: does the response actually stick to the financial evidence in the instance, or does it drift into assumptions the model made up on its own? Enterprise financial decisions have to trace back to authoritative documents, not to whatever the model happened to recall.

The score itself comes down to how well the response correlates with the financial evidence it was given, claims that aren't backed by that evidence, facts that were simply invented, or statements that contradict it all pull the score down. This check works the same way whether or not a model bothers to cite its sources explicitly, since plenty of the systems tested don't produce citation markers at all.

A separate check catches hallucination specifically: factual claims that cannot be traced back to the supplied evidence, or that flatly contradict it. Between the two checks, H1 is really asking one thing, can this model's financial reasoning be trusted to stay inside the evidence it was given.

\subsubsection{H2. Financial Computation}

Enterprise finance runs on calculation, valuation, ratio analysis, forecasting, and every other flavor of quantitative reasoning, and a small arithmetic slip here can cascade into a materially wrong recommendation. H2 exists because of that: it scores whether the model's figures match the reference answers, and separately whether the reasoning stays numerically consistent with itself all the way through the response, not just at the final line. Get both right and a model is producing the kind of dependable computation that financial analysis actually depends on.

\subsubsection{H3. India-specific Financial Expertise}

LLMs are generally fine at finance in the abstract, but "finance in the abstract" is not what an Indian enterprise needs, it needs a model that actually knows Indian regulation, taxation law, accounting practice, and market convention. H3 instances test exactly that: regulatory accuracy, depth of specific knowledge, whether the interpretation fits the Indian context, and whether Indian financial concepts are applied correctly rather than approximated from a global template. The point is to separate genuine India-specific expertise from finance knowledge that merely sounds fluent.

\subsubsection{H4. Deliverable Readiness}

Correctness is not the finish line for H4, an enterprise output also has to be complete, well-structured, actionable, and something someone could hand off immediately. Scoring here looks at completeness, organization, professionalism, and actionability: does the response contain the analytical elements it should, is it structured logically, does it end in a clear recommendation, and is it actually relevant to work like investment research, valuation, due diligence, compliance, advisory, or portfolio analysis. Put simply, H4 asks whether a financial professional could use the output as-is, not whether it happens to be factually accurate.

\subsubsection{Enterprise-Oriented Metric Integration}

These metrics are not reported in isolation. Each hypothesis's constituent metrics collapse into one hypothesis-level score, following the grouping in Table~\ref{tab:evaluation_metrics} and the H1--H4 breakdown above, so the individual metrics stay available when something needs diagnosing, while cross-model ranking still gets one clean number per hypothesis to work from.

\subsection{Scoring Framework}

Each benchmark instance is scored on a continuous 0--100 scale, with the scoring method determined by the instance's answer format rather than applied uniformly across the benchmark. Instances with a deterministic, objectively checkable answer format, including multiple-choice selection and numeric values expressed with a stated tolerance, are scored by automatic evaluation: the model's response is parsed for the relevant value and compared directly against the SME-calibrated golden reference answer, with the applicable tolerance band applied where the benchmark instance specifies one. Instances that require semantic judgment, including short-form conceptual answers, long-form analytical responses, and rubric-graded enterprise deliverables, are scored by the LLM judge described in Section~V-C, which is given the benchmark prompt, the model's full response, the golden reference answer, and the associated evaluation rubric, and returns a 0--100 score together with a Correct, Partial, or Incorrect verdict and a short justification. The same judge model is held constant across every candidate model evaluated in this study so that grading standards do not vary across the models being compared.

Instance-level scores are aggregated by unweighted mean at two successive levels: first by capability, averaging every benchmark instance mapped to that capability; then by category, averaging across the constituent capabilities of that category. The overall model score is computed separately, as the instance-weighted average across all 1,194 benchmark instances, which is equivalent to a flat mean over every graded instance rather than an equal-weight average of the seven category scores; categories with more benchmark instances, such as Content Generation with 229, therefore contribute proportionally more to the overall score than smaller categories, such as Enterprise Knowledge with 127. This aggregation scheme is what supports the multi-level evaluation described in Section~V-A, allowing a single model to be examined at the instance, capability, category, or overall level without recomputing the underlying scores.

\section{Experimental Results}

\subsection{Overall Benchmark Performance}

Table~\ref{tab:overall_ranking} reports the overall benchmark score for each of the ten evaluated models, averaged across all 1,194 benchmark instances under the scoring framework described in Section~V-E.

\begin{table}[H]
\centering
\caption{Overall Benchmark Performance (N = 1{,}194)}
\label{tab:overall_ranking}
\scriptsize
\setlength{\tabcolsep}{6pt}
\begin{tabular*}{\columnwidth}{@{\extracolsep{\fill}}clr@{}}
\toprule
\textbf{Rank} & \textbf{Model} & \textbf{Avg. Score} \\
\midrule
1 & Claude Sonnet 5 & 83.2 \\
2 & Gemini 3.6 Flash & 83.0 \\
3 & Gemini 3.1 Pro Preview & 82.9 \\
4 & Claude Opus 5 & 81.6 \\
5 & GPT-OSS 120B & 80.6 \\
6 & GPT-4.1 & 74.3 \\
7 & Llama 4 Scout 17B & 74.1 \\
8 & DeepSeek R1 Distill Qwen 32B & 73.5 \\
9 & GLM 4.7 Flash & 71.3 \\
10 & Qwen3 30B A3B & 70.0 \\
\bottomrule
\end{tabular*}
\end{table}

The top four models are separated by less than two points, and the top three specifically fall within a 0.3-point band, so this is best read as a tightly clustered frontier rather than a clear ranking among Claude Sonnet 5, Gemini 3.6 Flash, Gemini 3.1 Pro Preview, and Claude Opus 5; differences of this size are within the noise introduced by LLM-judge grading on the 55.4\% of benchmark instances that require semantic assessment rather than deterministic scoring. The more notable result is GPT-OSS 120B placing fifth overall, ahead of GPT-4.1 and every other open-weight model tested: an open-weight model outperforming a widely deployed closed baseline on this benchmark.

Averaged across the five closed-source and five open-weight models, closed models scored 81.0 and open-weight models scored 73.9, a gap of roughly seven points. This gap is driven primarily by the two lowest-scoring open-weight models, Qwen3 30B A3B and GLM 4.7 Flash, rather than by open models trailing uniformly; as noted above, GPT-OSS 120B outperforms one of the five closed-source models evaluated, GPT-4.1.

\subsection{Category-wise Performance}

Table~\ref{tab:category_scores} reports the mean score per capability category, averaged across all ten models. Categories align with the four research hypotheses from Section~I as follows: H1 (Grounding and Trust) is most directly measured by Enterprise Knowledge, where every benchmark instance requires the model to ground its answer in supplied firm data-room, CRM, or precedent material; H2 (Financial Computation) is measured by Financial Reasoning; H3 (India-specific Financial Expertise) is measured by the Indian Regulatory Grounding (SEBI/RBI/BRSR) capability within Domain Knowledge, which the ten models answered at 90.9 on average; and H4 (Deliverable Readiness) is measured by Content Generation. The remaining three categories, Workflow Understanding, Continuous Learning, and Enterprise AI Deployment, are not tied to a single hypothesis; they instead provide broader production-readiness signal, covering process sequencing, adaptation to firm-specific feedback, and enterprise deployment fit, that supplements the four core hypotheses rather than testing any one of them directly.

\begin{table}[H]
\centering
\caption{Category-wise Average Performance (all models)}
\label{tab:category_scores}
\scriptsize
\setlength{\tabcolsep}{6pt}
\begin{tabular*}{\columnwidth}{@{\extracolsep{\fill}}lr@{}}
\toprule
\textbf{Capability Category} & \textbf{Avg. Score} \\
\midrule
Enterprise Knowledge (H1) & 96.3 \\
Enterprise AI Deployment & 93.5 \\
Financial Reasoning (H2) & 86.8 \\
Continuous Learning & 85.6 \\
Domain Knowledge & 83.6 \\
Workflow Understanding & 72.9 \\
Content Generation (H4) & 42.0 \\
\bottomrule
\end{tabular*}
\end{table}

The Content Generation category is the standout result in this table: every evaluated model, including the four highest overall performers, drops sharply on tasks that require drafting a complete enterprise deliverable rather than answering a bounded question. That drop is exactly what the H4 hypothesis predicted: scoring well on knowledge and reasoning does not mean a model can produce a usable deliverable. Since this category carries the paper's central finding, it is worth breaking down properly rather than leaving it at one average. Table~\ref{tab:content_generation_per_model} gives the per-model numbers behind the 42.0, at the same resolution as Table~\ref{tab:dcf_lbo} for Financial Reasoning, and the top four sit in a tight 46.2--49.8 band while the full field ranges all the way down to 33.2, which tells you this is not two weak models dragging the average down but something close to a universal ceiling. Table~\ref{tab:content_generation_low} then lists the weakest individual capabilities within Content Generation and Workflow Understanding, and every one of them is long-form drafting or multi-step process sequencing rather than a single bounded answer.

\begin{table}[H]
\centering
\caption{Content Generation (H4): Per-Model Average}
\label{tab:content_generation_per_model}
\scriptsize
\setlength{\tabcolsep}{6pt}
\begin{tabular*}{\columnwidth}{@{\extracolsep{\fill}}lr@{}}
\toprule
\textbf{Model} & \textbf{Avg. Score} \\
\midrule
Claude Sonnet 5 & 49.8 \\
Gemini 3.1 Pro Preview & 49.7 \\
Gemini 3.6 Flash & 48.0 \\
Claude Opus 5 & 46.2 \\
GPT-4.1 & 44.2 \\
GPT-OSS 120B & 44.1 \\
DeepSeek R1 Distill Qwen 32B & 42.8 \\
Llama 4 Scout 17B & 42.7 \\
Qwen3 30B A3B & 40.1 \\
GLM 4.7 Flash & 33.2 \\
\bottomrule
\end{tabular*}
\end{table}

\begin{table}[H]
\centering
\caption{Lowest-Scoring Capabilities (all models)}
\label{tab:content_generation_low}
\scriptsize
\setlength{\tabcolsep}{6pt}
\begin{tabular*}{\columnwidth}{@{\extracolsep{\fill}}lr@{}}
\toprule
\textbf{Capability} & \textbf{Avg. Score} \\
\midrule
IC Memo / DD Report Drafting & 30.8 \\
CIM / Teaser / Mgmt. Presentation Drafting & 41.4 \\
Company Profiles / Tear Sheets & 47.7 \\
Sell-Side Process (sequencing) & 49.9 \\
IC Memo Workflow & 51.8 \\
Client/LP \& Cross-Asset Reporting & 56.4 \\
\bottomrule
\end{tabular*}
\end{table}

Flip to the top of the leaderboard and the pattern reverses cleanly: Firm Data Room / VDR Grounding (99.6), Historical Deal Precedent Library (99.2), Institutional Memory of Preferences (98.9), and Three-Statement Linkage Checks (98.8) are the four highest-scoring capabilities, and every one of them is a narrow extraction or lookup task grounded in a single document. Put next to Table~\ref{tab:content_generation_low}, all ten models tell the same story: they are strongest when grounding is bounded to one document and weakest once the task opens up into multi-step generation, which is precisely the distinction the H1/H4 split in Section~I was built to expose.

\subsection{Comparative Analysis}

Beyond the aggregate closed-versus-open gap reported in Section~VI-A, the benchmark surfaces a second and arguably more actionable comparative signal: which capabilities produce the widest spread \emph{between} models, as opposed to capabilities where all models are uniformly strong or weak. Table~\ref{tab:dcf_lbo} reports per-model scores on DCF Construction \& Audit and LBO Construction \& Audit, the two Financial Reasoning capabilities with the largest inter-model variance in the benchmark.

\begin{table}[H]
\centering
\caption{Financial Computation (H2): DCF and LBO Construction \& Audit}
\label{tab:dcf_lbo}
\scriptsize
\setlength{\tabcolsep}{5pt}
\begin{tabular*}{\columnwidth}{@{\extracolsep{\fill}}lrr@{}}
\toprule
\textbf{Model} & \textbf{DCF} & \textbf{LBO} \\
\midrule
Claude Sonnet 5 & 92.2 & 96.7 \\
Gemini 3.6 Flash & 98.5 & 90.4 \\
Gemini 3.1 Pro Preview & 94.8 & 90.3 \\
Claude Opus 5 & 79.5 & 42.1 \\
GPT-OSS 120B & 56.2 & 99.6 \\
GPT-4.1 & 45.3 & 98.6 \\
Llama 4 Scout 17B & 96.3 & 81.7 \\
DeepSeek R1 Distill Qwen 32B & 53.3 & 66.7 \\
GLM 4.7 Flash & 55.0 & 59.5 \\
Qwen3 30B A3B & 28.3 & 30.8 \\
\bottomrule
\end{tabular*}
\end{table}

Two patterns stand out. First, both capabilities span nearly the full 0--100 range across the ten models, in contrast to categories such as Enterprise Knowledge where every model scores above 90; multi-step financial modeling is where model selection has the largest practical consequence for an enterprise deployment, not the categories with the lowest average score. Second, the two capabilities do not rank models consistently with each other: GPT-4.1 and GPT-OSS 120B are among the weakest models on DCF construction but the strongest on LBO construction, while Claude Opus 5 shows the reverse pattern. This indicates that a model's aggregate Financial Reasoning score in Table~\ref{tab:category_scores} can mask capability-specific weaknesses that only appear when the category is decomposed, reinforcing the case for capability-level rather than category-level reporting in production model selection.

Take Gemini 3.6 Flash and Gemini 3.1 Pro Preview from that clustered top four: 83.0 versus 82.9 overall looks like a coin flip, but it isn't uniform agreement underneath, it's two models winning different things that happen to cancel out. Pro Preview is ahead on Domain Knowledge (93.1 vs. 91.1) and Content Generation (49.7 vs. 48.0); Flash pulls ahead on Workflow Understanding (79.9 vs. 76.5) and Financial Reasoning. So a 0.1-point overall gap is not really Flash beating Pro Preview, it's the two models trading capability-specific wins that happen to net out to almost nothing.

\subsection{Qualitative Analysis}

One thing the numbers alone would have hidden: Claude Opus 5 refused 16 of its 1,194 instances outright (1.3\%), each one a safety-classifier refusal filed under \texttt{cyber}, and that held even after the request was rerouted through the provider's own recommended fallback model, which refused the same content again. None of the 16 is remotely security-related, they're ordinary private-equity content, spread across four Content Generation capabilities: Company Profiles / Tear Sheets / Sponsor Overviews (6), Client/LP \& Consolidated Cross-Asset Reporting (5), CIM / Teaser / Management Presentation Drafting (4), and CRM / Relationship Memory (1). Claude Sonnet 5 answered every one of those same 16 without a single refusal. Rather than excluding these from Claude Opus 5's numbers, they were scored as Incorrect (0), so Table~\ref{tab:overall_ranking} stays a fair comparison across all ten models.

That behavior speaks directly to H1. Trust and grounding are supposed to mean a model handles benign enterprise financial content, not that it refuses to touch it, and a safety classifier tuned tightly enough to produce false positives on ordinary tear sheets is its own production-readiness problem, separate entirely from whether the model can reason well. Scoring at the instance level is exactly what surfaces this: it would otherwise have shown up as nothing more than an unexplained dip in one model's aggregate score.

\section{Conclusion}

Most financial LLM benchmarks ask which model scores highest on question answering. This work asked a narrower and, we'd argue, more useful question: can an investment professional actually trust an LLM in production. The VAIA Finance Readiness Benchmark answers this by organizing 1,194 benchmark instances across seven enterprise capability categories and scoring ten current frontier and near-frontier LLMs, five closed-source and five open-weight, under an identical prompting and evaluation protocol.

The results in Section~VI support the motivating hypotheses rather than merely restating them. The five closed models and the strongest open-weight model cluster tightly on bounded, evidence-grounded tasks such as data-room extraction and three-statement linkage, several of them exceeding 95 average score. That same set of models drops to an average of 42 on Content Generation, the category most directly tied to producing a professional enterprise deliverable rather than answering a bounded question. No model tested closes this gap. This is the central empirical finding of the study: strong performance on knowledge and reasoning benchmarks, including the ones reported in Table~\ref{tab:category_scores} for this benchmark itself, does not predict a model's readiness to produce the investment memoranda, CIMs, and due-diligence deliverables that define production use in an investment firm. Financial computation showed a related but distinct pattern, wide variance between models on DCF and LBO construction and audit that does not correlate across the two capabilities, indicating that capability-level rather than category-level evaluation is necessary to select a model for a specific enterprise workflow.

Two limitations bound how these results should be read. First, semantic and rubric-based grading in this study relies on a single LLM judge, GPT-OSS 120B, scored against SME-authored golden answers and rubrics fixed prior to evaluation. To check this judge specifically on Content Generation, the category the paper's central finding rests on, an SME hand-graded a stratified random sample of 40 Content Generation responses instance by instance, spread across all four constituent capabilities and across the ten candidate models, blind to both model identity and the judge's original score. Averaged over the sample, the SME's scores (mean 62.4) were substantially higher than the judge's (mean 40.2) on the identical 40 responses, but the more informative result is at the instance level: a mean absolute difference of 37.7 points, a Pearson correlation of only 0.28 between the two sets of scores, and exact three-way verdict agreement (Correct, Partial, or Incorrect) on 18 of 40 instances, 45\%. The disagreement runs in both directions rather than the judge being uniformly stricter: of the 15 instances the SME rated Correct, the judge agreed on 8 but rated 6 Incorrect; of the 13 instances the SME rated Incorrect, the judge agreed on 9 but rated 3 Correct. This indicates that the judge's grading on Content Generation is noisy relative to a human reviewer at the level of individual instances, even though both graders agree that this category is the weakest in the benchmark and both independently identified the same four instances as severity-critical failures. The exact per-model and per-capability Content Generation numbers reported in this study should be read as indicative of a real and large capability gap rather than as precise estimates, and the low instance-level agreement is itself a finding: it argues for scaling this human-calibration exercise to the rest of the benchmark before the per-instance LLM-judge scores are relied on for fine-grained comparisons. Second, category scores in this study are unweighted means across their constituent capabilities, so within a category, a narrowly-scoped capability with few benchmark instances carries the same aggregation weight as a broader capability with many; capability-level scores such as those in Table~\ref{tab:content_generation_low} should be read alongside the category averages rather than in place of them. The overall model score, by contrast, is instance-weighted rather than category-weighted, as described in Section~V-E, so it is not simply the mean of the seven category scores in Table~\ref{tab:category_scores}. The Claude Opus 5 refusal behavior discussed in Section~VI-D is a further reminder that production readiness includes calibration failures as well as capability gaps.

Future work follows directly from these limitations: extending the instance-level human-calibration exercise from this 40-instance Content Generation sample to the rest of the benchmark, both to raise the correlation between judge and human scoring and to establish whether the same instance-level noise is present in categories that scored more uniformly high, where it would be easier to miss; an expanded and more granular Content Generation evaluation given how much production-relevant variance this study found concentrated there; and extending the benchmark to autonomous multi-step agentic execution, which requires a live execution environment rather than single-turn prompting and is a natural next phase for this line of evaluation. Taken together, the benchmark and the results reported here are intended to give both researchers and enterprises a reproducible way to ask not just how capable a Finance Vertical LLM is, but specifically where it is, and is not, ready for production.

\bibliographystyle{IEEEtran}
\bibliography{references}

\end{document}